\documentclass[conference]{IEEEtran}
\IEEEoverridecommandlockouts

\usepackage{amsfonts}
\usepackage{amsmath}
\usepackage{amsthm}
\usepackage{braket}
\usepackage{cite}
\usepackage[hidelinks]{hyperref}
\usepackage{proof}

\newcommand\kw[1]{\textup{\textbf{#1}}}
\newcommand\qif[3]{\kw{if}\ #1\ \kw{then}\ #2\ \kw{else}\ #3}
\newcommand\unitary[2]{#2 \mathrel{*\!\!=} #1}
\newcommand\alloc[1]{\kw{new}\ \kw{qbit}\ #1}
\newcommand\discard[1]{\kw{discard}\ #1}
\newcommand\measure[1]{\kw{measure}\ #1}
\newcommand\id{\kw{skip}}

\newcommand\hilbert{\mathcal H}
\newcommand\linear[1]{\mathcal L(#1)}
\newcommand\judgment[3]{#2 \vdash #1 \mathrel\triangleright #3}
\newcommand\sem[1]{[\![#1]\!]}
\newcommand\semk[2]{\sem{#1}_{\mathrm K}^{#2}}
\newcommand\semc[2]{\sem{#1}_{\mathrm C}^{#2}}
\newcommand\ifop[3]{\mathrm{if}_{\mathrm #1}^{#2}(#3)}
\newcommand\trule[1]{(\mathrm{#1})}

\newtheorem{theorem}{Theorem}

\begin{document}

\title{Correcting Misconceptions About Quantum-Controlled Measurement
\thanks{© 2026 IEEE. Personal use of this material is permitted. Permission from IEEE must be obtained for all other uses, in any current or future media, including reprinting/republishing this material for advertising or promotional purposes, creating new collective works, for resale or redistribution to servers or lists, or reuse of any copyrighted component of this work in other works.}}

\author{
    \IEEEauthorblockN{Ulrik de Muelenaere}
    \IEEEauthorblockA{%
        \textit{University of Notre Dame}\\
        Notre Dame, IN, USA\\
        udemuele@nd.edu}
    \and
    \IEEEauthorblockN{Amr Sabry}
    \IEEEauthorblockA{%
        \textit{Indiana University}\\
        Bloomington, IN, USA\\
        sabry@iu.edu}
    \and
    \IEEEauthorblockN{Peter M. Kogge}
    \IEEEauthorblockA{%
        \textit{University of Notre Dame}\\
        Notre Dame, IN, USA\\
        kogge@nd.edu}
}

\maketitle

\begin{abstract}
    In a high-level quantum programming language, it is convenient to expose an if or case statement controlled on quantum data, so that the branches are executed in coherent superposition.
    The semantics for such a construct are relatively well understood when restricted to unitary branches, but its interaction with measurement introduces significant challenges.
    Bădescu and Panangaden proposed a denotational semantics for quantum-controlled measurement based on Kraus decompositions, and Ying gave an equivalent formulation.
    Barsse et al. gave a denotational semantics based on coherent quantum operations, as well as an operational semantics.
    We show that this operational semantics is a generalization of the previous work, as a specific choice of parameters recovers the earlier semantics.
    Regardless of the semantics chosen, we investigate how quantum-controlled measurement violates classical intuitions.
    In particular, the idempotent law, that ``$\qif{q}{S}{S}$'' is equivalent to ``$S$'', does not hold in general, contrary to published results.
\end{abstract}


\section{Introduction}

In quantum programming languages, we can distinguish between classical control and quantum control, that is, whether control flow is predicated on classical or quantum data.
Most quantum languages are limited to classical control, since quantum control is not yet as well understood.
However, quantum control would be a convenient feature for high-level quantum languages, as it allows structuring programs as in more familiar classical programming languages, although we will need to be careful, as quantum control does not always allow the same intuitions as classical control.

In addition to programming convenience, a direct realization of quantum control, such as the quantum switch, can enable computational advantage~\cite{colnaghiQuantumComputationProgrammable2012,araujoComputationalAdvantageQuantumcontrolled2014}.

A language allowing both quantum control and measurement introduces additional challenges~\cite{badescuQuantumAlternationProspects2015}.
Nevertheless, some languages combining these features have been proposed~\cite{badescuQuantumAlternationProspects2015,yingFoundationsQuantumProgramming2024,yingAlternationQuantumProgramming2014,valironSemanticsQuantumProgramming2022,daveCombiningQuantumClassical2025,barsseQuantumControlGeneral2026}.

The quantum switch has been realized in photonic systems~\cite{goswamiExperimentsQuantumCausality2020}.
However, fully general quantum control is believed not be physically realizable in the context of a higher-order language, requiring additional restrictions~\cite{hirataCausalityPureQuantum2026}.
In this work we study quantum control in first-order languages, which admit a realization through program transformations that lift measurements out of control flow constructs~\cite{hirataQuantumControlledMeasurements2024}.

Our first contribution is a realization that the operational semantics defined by Barsse et al.~\cite{barsseQuantumControlGeneral2026} can be generalized to define a family of semantics.
Their semantics is given in terms of four parameters, but they only study one choice of these parameters.
By considering a different choice of parameters, we show that this family contains semantics equivalent to existing denotational semantics~\cite{badescuQuantumAlternationProspects2015,yingFoundationsQuantumProgramming2024,yingAlternationQuantumProgramming2014}.
Our second contribution is a demonstration of the difficulty in applying classical intuitions to quantum control, by showing that, contrary to published results, the idempotent law holds only in specific cases, but not in general.

The remainder of this paper is organized as follows.
Sec.~\ref{sec:syntax-semantics} identifies a common syntax and gives an overview of the language semantics from prior work.
Sec.~\ref{sec:equivalence} shows how the operational semantics generalizes the denotational semantics.
Sec.~\ref{sec:unintuitive} investigates the idempotent law, showing in which cases it holds, or does not.
Finally, Sec.~\ref{sec:conclusion} concludes the paper and discusses future work.

\section{Syntax and Semantics}\label{sec:syntax-semantics}

Various prior works~\cite{badescuQuantumAlternationProspects2015,yingFoundationsQuantumProgramming2024,barsseQuantumControlGeneral2026} have proposed programming languages supporting both quantum control and measurement.
We give an overview of these languages.

\begin{figure*}
    \begin{gather*}
        \infer{\judgment \id \Gamma \Gamma}{} \qquad
        \infer{\judgment{S_0; S_1}{\Gamma}{\Gamma''}}{\judgment{S_0}{\Gamma}{\Gamma'} \qquad \judgment{S_1}{\Gamma'}{\Gamma''}} \qquad
        \infer{\judgment{\alloc q}{\Gamma}{q, \Gamma}}{} \qquad
        \infer{\judgment{\discard q}{q, \Gamma}{\Gamma}}{} \\
        \infer{\judgment{\unitary{U}{\bar q}}{\bar q, \Gamma}{\bar q, \Gamma}}{} \qquad
        \infer{\judgment{\measure q}{q, \Gamma}{q, \Gamma}}{} \qquad
        \infer{\judgment{\qif{q}{S_1}{S_0}}{q, \Gamma}{q, \Gamma'}}{\judgment{S_0}{\Gamma}{\Gamma'} \qquad \judgment{S_1}{\Gamma}{\Gamma'} \qquad q \notin \mathrm{Var}(S_0) \cup \mathrm{Var}(S_1)}
    \end{gather*}
    \caption{Well-formedness rules. We use the typical notation from formal logic, with conditions above the line and the conclusion below.}
    \label{fig:well-formed}
\end{figure*}

\subsection{Syntax}

Each existing work proposed a different syntax.
Since our focus here is on semantics, and the syntaxes are structurally similar, we can standardize on a single syntax, very similar to the one from Ref.~\cite{badescuQuantumAlternationProspects2015}.
\emph{Statements} have the following grammar:
\begin{multline*}
    S ::= \id
        \mid S_0; S_1
        \mid \alloc q
        \mid \discard q \\
        \mid \unitary{U}{\bar q}
        \mid \measure q
        \mid \qif{q}{S_1}{S_0}.
\end{multline*}

The $\id$ statement has no effect, $S_0; S_1$ performs the two statements in sequence, $\alloc q$ allocates a qubit $q$ in the state $\ket0$, $\discard q$ discards qubit $q$, $\unitary{U}{\bar q}$ applies unitary $U$ to the list of qubits $\bar q$, and $\measure q$ measures $q$ in the computational basis\footnote{
    Existing languages have a statement like $\kw{measure}\ q\ \kw{then}\ S_1\ \kw{else}\ S_0$ instead, which performs classical control on the measurement result.
    Our syntax allows expressing the same program as $\measure q; \qif{q}{S_1}{S_0}$.
}.

Finally, $\qif{q}{S_1}{S_0}$ performs statement $S_1$ when $q$ is in state $\ket1$, and $S_0$ when $q$ is in state $\ket0$, acting in coherent superposition.
This primitive can be used to built familiar operations, such as the \textsc{cnot} gate with control qubit $c$ and target qubit $t$,
\begin{equation*}
    \qif{c}{\unitary X t}{\id}.
\end{equation*}

\subsection{Well-Formedness}

In this language, all variables are qubits, so that a \emph{typing context} $\Gamma$ is simply a list of variable names, all implicitly of type $\kw{qbit}$.
Each context $\Gamma$ therefore has an associated Hilbert space $\hilbert_\Gamma = \mathbb C^{2^{|\Gamma|}}$.

A \emph{program} $(\Gamma; S)$ consists of an input context $\Gamma$ and statement $S$.

A \emph{judgment} of the form $\judgment{S}{\Gamma}{\Gamma'}$ indicates that $(\Gamma; S)$ is a well-formed program with output context $\Gamma'$.
Well-formedness is derived from the inference rules in \figurename~\ref{fig:well-formed}---largely identical to the ones from Ref.~\cite{barsseQuantumControlGeneral2026}---where $\mathrm{Var}(S)$ denotes the set of variables referenced in $S$.
The unique output context for a well-formed program $(\Gamma; S)$ is denoted by $\Gamma^S = \Gamma'$.

Such a well-formed program $(\Gamma; S)$ describes a quantum operation, or superoperator, from $\hilbert_\Gamma$ to $\hilbert_{\Gamma'}$.
Formally, a \emph{superoperator} is a completely positive trace non-increasing linear map from $\linear{\hilbert_\Gamma}$ to $\linear{\hilbert_{\Gamma'}}$, where $\linear{\hilbert}$ denotes the set of linear operators on $\hilbert$.

A semantics interpreting programs directly as as superoperators, would not be compositional with respect to the quantum control structure.
As an example, the statements $\unitary X t$ and $\unitary{-X}t$ describe the same superoperator, as they only differ by a global phase.
However, when substituted for $[\cdot]$ into the context
\begin{equation*}
    \qif{c}{[\cdot]}{\unitary X t},
\end{equation*}
they describe distinct unitary operators $I_c \otimes X_t$ and $Z_c \otimes X_t$, respectively.

\subsection{Denotational Semantics in Kraus Decompositions}

Bădescu and Panangaden~\cite{badescuQuantumAlternationProspects2015} interpret programs as Kraus decompositions of superoperators.
A Kraus decomposition $\{E_i\}$, with $\sum_i E_i^\dag E_i \leq I$, is a non-unique representation for the superoperator that maps
\begin{equation*}
    \rho \mapsto \sum_i E_i \rho E_i^\dag.
\end{equation*}
The composition of Kraus decompositions is the multiset\footnote{
    Reference~\cite{badescuQuantumAlternationProspects2015} defines the composition by removing zero operators from this multiset, and replacing any operator $K$ repeated $n$ times, by $\sqrt n K$, but we disregard those steps here.
}
\begin{equation*}
    \mathcal S \circ \mathcal T = \{EF \mid E \in \mathcal S, F \in \mathcal T\}.
\end{equation*}

The denotational semantics assigns to each well-formed program $(\Gamma; S)$, a Kraus decomposition $\semk S \Gamma$ of the corresponding superoperator $\linear{\hilbert_\Gamma} \to \linear{\hilbert_{\Gamma^S}}$, given by:
\begin{align*}
    \semk{\id}{\Gamma} & = \{I_\Gamma\} \\
    \semk{S_0; S_1}{\Gamma} & = \semk{S_1}{\Gamma^{S_0}} \circ \semk{S_0}{\Gamma} \\
    \semk{\alloc q}{\Gamma} & = \{\ket0_q \otimes I_\Gamma\} \\
    \semk{\discard q}{q, \Gamma} & = \{\bra0_q \otimes I_\Gamma, \bra1_q \otimes I_\Gamma\} \\
    \semk{\unitary{U}{\bar q}}{\bar q, \Gamma} & = \{U_{\bar q}\} \\
    \semk{\measure q}{q, \Gamma} & = \{\Pi_0^q, \Pi_1^q\} \\
    \semk{\qif{q}{S_1}{S_0}}{q, \Gamma} & = \ifop{K}{q}{\semk{S_0}{\Gamma}, \semk{S_1}{\Gamma}},
\end{align*}
where
\begin{equation*}
    \Pi_0^q = \ket0\bra0_q, \qquad \Pi_1^q = \ket1\bra1_q,
\end{equation*}
and
\begin{multline*}
    \ifop{K}{q}{\mathcal S, \mathcal T} = \\ \left\{ \Pi_0^q \otimes \frac{E}{\sqrt{|\mathcal T|}} + \Pi_1^q \otimes \frac{F}{\sqrt{|\mathcal S|}} \mid E \in \mathcal S, F \in \mathcal T \right\}.
\end{multline*}

In principle, we could choose a different Kraus decomposition, with an arbitrary phase, for each of these statements.
However, these canonical decompositions are chosen to give the intuitive semantics when combined in an $\kw{if}$ statement.

The language QuGCL~\cite{yingFoundationsQuantumProgramming2024,yingAlternationQuantumProgramming2014} includes a $\kw{qif}$ statement that can be controlled on multiple qubits in any basis.
This language also has a semantics in Kraus decompositions, reformulated as operator-valued functions, with a superoperator semantics built on top.
When restricted to a single control qubit in the computational basis, the Kraus decomposition semantics is equivalent to the one presented here.

\begin{figure*}
    \begin{gather*}
        \infer[\trule{SK}]{
            [\id, \ket\psi]_\Gamma \xrightarrow1 \ket\psi
        }{} \qquad
        \infer[\trule S]{
            [S_0; S_1, \ket\psi]_\Gamma \xrightarrow{\nu_0 \nu_1} \ket{\psi''}
        }{
            [S_0, \ket\psi]_\Gamma \xrightarrow{\nu_0} \ket{\psi'} \qquad
            [S_1, \ket{\psi'}]_{\Gamma^{S_0}} \xrightarrow{\nu_1} \ket{\psi''}
        } \\
        \infer[\trule N]{
            [\alloc q, \ket\psi]_\Gamma \xrightarrow1 \ket0_q \otimes \ket\psi
        }{} \qquad
        \infer[\trule{D_0}]{
            [\discard q, \ket\psi]_{q, \Gamma} \xrightarrow\alpha \bra0_q \ket\psi
        }{} \qquad
        \infer[\trule{D_1}]{
            [\discard q, \ket\psi]_{q, \Gamma} \xrightarrow\beta \bra1_q \ket\psi
        }{} \\
        \infer[\trule U]{
            [\unitary{U}{\bar q}, \ket\psi]_{\bar q, \Gamma} \xrightarrow1 U_{\bar q} \ket\psi
        }{} \qquad
        \infer[\trule{M_0}]{
            [\measure q, \ket\psi]_{q, \Gamma} \xrightarrow\gamma \Pi_0^q \ket\psi
        }{} \qquad
        \infer[\trule{M_1}]{
            [\measure q, \ket\psi]_{q, \Gamma} \xrightarrow\delta \Pi_1^q \ket\psi
        }{} \\
        \infer[\trule Q]{
            [\qif{q}{S_1}{S_0}, \ket\psi]_{q, \Gamma} \xrightarrow{\nu_0 \nu_1} \nu_1 \ket0_q \otimes \ket{\psi_0} + \nu_0 \ket1_q \otimes \ket{\psi_1}
        }{
            [S_0, \bra0_q \ket\psi]_\Gamma \xrightarrow{\nu_0} \ket{\psi_0} \qquad
            [S_1, \bra1_q \ket\psi]_\Gamma \xrightarrow{\nu_1} \ket{\psi_1}
        }
    \end{gather*}
    \caption{Operational semantics. Each inference rule is identified by a parenthesized label.}
    \label{fig:operational}
\end{figure*}

\subsection{Denotational Semantics in Coherent Quantum Operations}

Barsse et al.~\cite{barsseQuantumControlGeneral2026} instead interpret a program $(\Gamma; S)$ as a \emph{coherent quantum operation} $(\mathcal C, F)$, consisting of a superoperator $\mathcal C : \linear{\hilbert_\Gamma} \to \linear{\hilbert_{\Gamma^S}}$ and a linear map $F : \hilbert_\Gamma \to \hilbert_{\Gamma^S}$ between the same pair of Hilbert spaces.
Informally, the linear map $F$ determines a ``default'' operator applied in the absence of an input.
Coherent quantum operations compose pairwise:
\begin{equation*}
    (\mathcal C_1, F_1) \circ (\mathcal C_0, F_0) = (\mathcal C_1 \circ \mathcal C_0, F_1 F_0).
\end{equation*}

Their denotational semantics is given by:
\begin{align*}
    \semc{\id}{\Gamma} & = (\mathcal I_\Gamma, I_\Gamma) \\
    \semc{S_0; S_1}{\Gamma} & = \semc{S_1}{\Gamma^{S_0}} \circ \semc{S_0}{\Gamma} \\
    \semc{\alloc q}{\Gamma} & = (\Pi_0^q \otimes \mathcal I_\Gamma, \ket0_q \otimes I_\Gamma) \\
    \semc{\discard q}{q, \Gamma} & = (\mathrm{Tr}_q, \bra0_q \otimes I_\Gamma) \\
    \semc{\unitary{U}{\bar q}}{\bar q, \Gamma} & = (U_{\bar q} (\cdot) U_{\bar q}^\dag, U_{\bar q}) \\
    \semc{\measure q}{q, \Gamma} & = (\Pi_0^q + \Pi_1^q, \Pi_0^q) \\
    \semc{\qif{q}{S_1}{S_0}}{q, \Gamma} & = \ifop{C}{q}{\semc{S_0}{\Gamma}, \semc{S_1}{\Gamma}},
\end{align*}
where
\begin{multline*}
    \ifop{C}{q}{(\mathcal C_0, F_0), (\mathcal C_1, F_1)} = \\ (\Pi_0^q \otimes C_0 + \Pi_1^q \otimes C_1 + (\Pi_0^q \otimes F_0)(\cdot)(\Pi_1^q \otimes F_1^\dag) \\ + (\Pi_1^q \otimes F_1)(\cdot)(\Pi_0^q \otimes F_0^\dag), \Pi_0^q \otimes F_0 + \Pi_1^q \otimes F_1).
\end{multline*}

\subsection{Operational Semantics}

Barsse et al.~\cite{barsseQuantumControlGeneral2026} also give an operational semantics defined in terms of probabilistic transitions.
We write
\begin{equation*}
    [S, \ket\psi]_\Gamma \xrightarrow\nu \ket{\psi'}
\end{equation*}
to say that the program $(\Gamma; S)$ maps state $\ket\psi$ to $\ket{\psi'}$, with probability $\frac{\Vert\ket{\psi'}\Vert^2}{\Vert\ket\psi\Vert^2}$.
They suggest interpreting the coefficient $\nu$ as a bit indicating a default transition, but more generally any complex amplitude is possible.
For any choice of coefficients $\alpha$, $\beta$, $\gamma$ and $\delta$ satisfying
\begin{equation}\label{eq:normalized}
    |\alpha|^2 + |\beta|^2 = |\gamma|^2 + |\delta|^2 = 1,
\end{equation}
the semantics is given by \figurename~\ref{fig:operational}.
This normalization condition ensures that, for any set of transitions
\begin{equation*}
    [S, \ket\psi]_\Gamma \xrightarrow{\nu_i} \ket{\psi_i},
\end{equation*}
we have
\begin{equation}\label{eq:normalized-nu}
    \sum_i |\nu_i|^2 = 1.
\end{equation}

The coefficients $\alpha$ and $\beta$ determine the weight assigned to the $\ket0$ and $\ket1$ outcomes when discarding a qubit, which affects Rule~(Q) for the \kw{if} statement.
In particular, only transitions with nonzero coefficients can occur in coherent superposition.
Similarly, $\gamma$ and $\delta$ control the outcomes of a measurement.

\section{Family of Semantics}\label{sec:equivalence}

By varying the coefficients, the operational semantics describes a family of semantics for quantum-controlled measurement.

If one chooses the coefficients $\alpha=\gamma=1$ and $\beta=\delta=0$, then the operational semantics is equivalent to the denotational semantics in coherent quantum operations, as shown in Ref.~\cite{barsseQuantumControlGeneral2026}.
We will show that, with a different choice of coefficients---$\alpha=\beta=\gamma=\delta=\frac1{\sqrt2}$---the operational semantics is instead equivalent to the Kraus operator semantics.

\begin{theorem}
    For any statement $(\Gamma; S)$ with Kraus operator semantics
    \begin{equation}\label{eq:kraus}
        \semk S \Gamma = \{E_i\}_{i=1,\dots,n},
    \end{equation}
    the possible transitions in the operational semantics with $\alpha=\beta=\gamma=\delta=\frac1{\sqrt2}$ are exactly
    \begin{equation}\label{eq:transitions}
        [S, \ket\psi]_\Gamma \xrightarrow{\frac1{\sqrt n}} E_i \ket\psi.
    \end{equation}
\end{theorem}

By definition, the Kraus decomposition~\eqref{eq:kraus} describes the superoperator that maps
\begin{equation*}
    \rho \mapsto \sum_i E_i \rho E_i^\dag.
\end{equation*}
The set of transitions~\eqref{eq:transitions} from the same initial state $\ket\psi$ describe the mapping
\begin{equation*}
    \ket\psi\bra\psi \mapsto \sum_i E_i \ket\psi\bra\psi E_i^\dag,
\end{equation*}
which, when extended linearly to operate on a mixed state, gives the same superoperator.

Therefore this theorem shows that, regardless of whether we use the Kraus operator semantics or the operational semantics, the program $(\Gamma; S)$ is interpreted as the same superoperator.

\begin{proof}
    We use structural induction on the syntax of $S$.
    The base cases
    \begin{equation*}
        S ::= \id \mid \alloc q \mid \discard q \mid \unitary{U}{\bar q} \mid \measure q
    \end{equation*}
    are trivial.

    For the remaining cases, assume the proposition holds for
    \begin{equation*}
        \semk{S_0}{} = \{E_i\}_{i=1,\dots,n} \quad \text{and} \quad \semk{S_1}{} = \{F_j\}_{j=1,\dots,m}.
    \end{equation*}

    Now, for each $E_i$ and $F_j$, we derive the transition
    \begin{equation*}
        \infer[\trule S]{
            [S_0; S_1, \ket\psi]_{\Gamma} \xrightarrow{\frac1{\sqrt{nm}}} F_j E_i \ket\psi,
        }{
            [S_0, \ket\psi]_{\Gamma} \xrightarrow{\frac1{\sqrt n}} E_i \ket\psi \quad
            [S_1, E_i \ket\psi]_{\Gamma^{S_0}} \xrightarrow{\frac1{\sqrt m}} F_j E_i \ket\psi
        }
    \end{equation*}
    which agrees with the denotational semantics
    \begin{equation*}
        \semk{S_0; S_1}{\Gamma} = \left\{ F_j E_i \mid E_i \in \semk{S_0}{\Gamma}, F_j \in \semk{S_1}{\Gamma^{S_0}} \right\}.
    \end{equation*}

    Similarly, for each $E_i$ and $F_j$,
    \begin{equation*}
        \infer[\trule Q]{
            \begin{gathered}\relax
                [\qif{q}{S_1}{S_0}, \ket\psi]_{q, \Gamma} \xrightarrow{\frac1{\sqrt{nm}}} \\ \frac1{\sqrt m} \ket0_q \otimes E_i \bra0_q \ket\psi + \frac1{\sqrt n} \ket1_q \otimes F_j \bra1_q \ket\psi,
            \end{gathered}
        }{
            \begin{gathered}\relax
                [S_0, \bra0_q \ket\psi]_\Gamma \xrightarrow{\frac1{\sqrt n}} E_i \bra0_q \ket\psi \\
                [S_1, \bra1_q \ket\psi]_\Gamma \xrightarrow{\frac1{\sqrt m}} F_j \bra1_q \ket\psi
            \end{gathered}
        }
    \end{equation*}
    which agrees with
    \begin{multline*}
        \semk{\qif{q}{S_1}{S_0}}{q, \Gamma} = \\ \left\{ \Pi_0^q \otimes \frac{E_i}{\sqrt m} + \Pi_1^q \otimes \frac{F_j}{\sqrt n} \mid E_i, F_j \right\}. \qedhere
    \end{multline*}
\end{proof}

\section{Idempotent Law}\label{sec:unintuitive}

When designing compiler passes or refactoring programs, it is important to be able to identify program transformations that preserve its behavior.
However, our classical intuitions may not carry over into quantum languages.
Ying~\cite{yingFoundationsQuantumProgramming2024} gives a set of four algebraic laws that can be used to reason about QuGCL programs.
In this section, we restate one of these laws for the quantum \kw{if} statement controlled on a single qubit.

The \emph{idempotent law} claims that, for any statement $S$,
\begin{equation*}
    \qif q S S \ \ = \ \ S.
\end{equation*}
This law does not hold in general for the family of operational semantics.
In particular, it does not hold for either denotational semantics discussed here.

First, we define the pair of programs that will serve as counterexample.
Let
\begin{equation}\label{eq:prog-m}
    M \ \ = \ \ \measure q,
\end{equation}
and
\begin{equation}\label{eq:prog-p}
    P \ \ = \ \ \qif c M M.
\end{equation}

By the operational semantics, program $(c, q; M)$ has two possible transitions:
\begin{align*}
    [M, \ket\psi]_{c, q} & \xrightarrow\gamma \Pi_0^q \ket\psi, \\
    [M, \ket\psi]_{c, q} & \xrightarrow\delta \Pi_1^q \ket\psi.
\end{align*}
On the other hand, program $(c, q; P)$ has four possible transitions, for every possible combination of the measurement outcome in the \kw{then} branch and the measurement outcome in the \kw{else} branch:
\begin{align*}
    [P, \ket\psi]_{c, q} & \xrightarrow{\gamma^2} \gamma \Pi_0^c \Pi_0^q \ket\psi + \gamma \Pi_1^c \Pi_0^q \ket\psi, \\
    [P, \ket\psi]_{c, q} & \xrightarrow{\gamma\delta} \delta \Pi_0^c \Pi_0^q \ket\psi + \gamma \Pi_1^c \Pi_1^q \ket\psi, \\
    [P, \ket\psi]_{c, q} & \xrightarrow{\gamma\delta} \gamma \Pi_0^c \Pi_1^q \ket\psi + \delta \Pi_1^c \Pi_0^q \ket\psi, \\
    [P, \ket\psi]_{c, q} & \xrightarrow{\delta^2} \delta \Pi_0^c \Pi_1^q \ket\psi + \delta \Pi_1^c \Pi_1^q \ket\psi.
\end{align*}

The behavior of these programs are intuitive when the control qubit $c$ is in a classical basis state.
Consider, for example, the initial state
\begin{equation*}
    \ket{\psi_1} = \ket0_c \otimes (c_0 \ket0_q + c_1 \ket1_q).
\end{equation*}
For $M$, then transitions are
\begin{align*}
    [M, \ket{\psi_1}]_{c, q} & \xrightarrow\gamma c_0 \ket0_c \ket0_q, \\
    [M, \ket{\psi_1}]_{c, q} & \xrightarrow\delta c_1 \ket0_c \ket1_q,
\end{align*}
while $P$ has
\begin{align*}
    [P, \ket{\psi_1}]_{c, q} & \xrightarrow{\gamma^2} \gamma c_0 \ket0_c \ket0_q, \\
    [P, \ket{\psi_1}]_{c, q} & \xrightarrow{\gamma\delta} \delta c_0 \ket0_c \ket0_q, \\
    [P, \ket{\psi_1}]_{c, q} & \xrightarrow{\gamma\delta} \gamma c_1 \ket0_c \ket1_q, \\
    [P, \ket{\psi_1}]_{c, q} & \xrightarrow{\delta^2} \delta c_1 \ket0_c \ket1_q. \\
\end{align*}
Due to Eq.~\eqref{eq:normalized}, both of these programs produce the state $\ket0_c \ket0_q$ with probability $|c_0|^2$, and the state $\ket0_c \ket1_q$ with probability $|c_1|^2$.
Effectively, only the $\ket0$ branch of the \kw{if} statement was evaluated.

Next, we consider as initial state the Bell state
\begin{equation}\label{eq:bell-state}
    \ket{\psi_2} = \frac1{\sqrt2} (\ket0_c \ket0_q + \ket1_c \ket1_q).
\end{equation}
The outcomes of $M$ are
\begin{align*}
    [M, \ket{\psi_2}]_{c, q} & \xrightarrow\gamma \frac1{\sqrt2} \ket0_c \ket0_q, \\
    [M, \ket{\psi_2}]_{c, q} & \xrightarrow\delta \frac1{\sqrt2} \ket1_c \ket1_q,
\end{align*}
while those of $P$ are
\begin{align*}
    [P, \ket{\psi_2}]_{c, q} & \xrightarrow{\gamma^2} \frac\gamma{\sqrt2} \ket0_c \ket0_q, \\
    [P, \ket{\psi_2}]_{c, q} & \xrightarrow{\gamma\delta} \frac1{\sqrt2} (\delta \ket0_c \ket0_q + \gamma \ket1_c \ket1_q), \\
    [P, \ket{\psi_2}]_{c, q} & \xrightarrow{\gamma\delta} 0, \\
    [P, \ket{\psi_2}]_{c, q} & \xrightarrow{\delta^2} \frac\delta{\sqrt2} \ket1_c \ket1_q.
\end{align*}
With the Kraus operator semantics ($\gamma=\delta=\frac1{\sqrt2}$), program $P$ performs the same measurement as program $M$ with probability $\frac12$, but it may also leave the state unchanged with probability $\frac12$.
Note that these four outcomes are not orthogonal, so this is no longer a projective measurement.
With the coherent quantum operation semantics ($\gamma=1$, $\delta=0$), however, both programs have the same outcomes.

\begin{theorem}
    The idempotent law does not hold for the Kraus operator semantics.
\end{theorem}

\begin{proof}
    Program $(c, q; M)$ from Eq.~\eqref{eq:prog-m} and program $(c, q; P)$ from Eq.~\eqref{eq:prog-p} serve as a counterexample.
    According to the idempotent law, these programs should be equivalent, but using Eq.~\eqref{eq:bell-state} as the initial state, program $P$ performs the same measurement as $M$ with probability $\frac12$, or leaves the state unchanged with probability $\frac12$.
\end{proof}

Note that, while this particular counterexample does not disprove the idempotent law for the coherent quantum control semantics, Ref.~\cite{barsseQuantumControlGeneral2026} gives a different counterexample for that case.

Ref.~\cite[Theorem 11.2]{yingFoundationsQuantumProgramming2024} claims that the idempotent law holds for QuGCL, even though it uses the Kraus operator semantics.
The proof of Theorem 11.2 is omitted because it ``is similar to but simpler than the proof of Theorem 11.4'', but by our analysis, the difference between these results is critical.
In particular, \cite[Theorem 11.4]{yingFoundationsQuantumProgramming2024}, which is correct, gives a different version of the idempotent law where the control qubits are local variables to be discarded.
The proof relies on an intermediate result, \cite[Theorem 11.3]{yingFoundationsQuantumProgramming2024}, which traces out these qubits, so that it is only valid when they are discarded.

The following theorem adapts the idempotent law from Ying's Theorem 11.4 to our syntax, and generalizes it to the full family of operational semantics.

\begin{theorem}
    For any unitary operator $U$ and statement $S$, the programs $(\Gamma; D)$ and $(\Gamma; S)$ are interpreted as the same superoperator under the operational semantics, where
    \begin{equation*}
        D \ \ = \ \ \alloc q; \unitary U q; \qif q S S; \discard q.
    \end{equation*}
\end{theorem}

\begin{proof}
    Assume that $S$ has transitions
    \begin{equation}\label{eq:s-transitions}
        [S, \ket\psi]_\Gamma \xrightarrow{\nu_i} \ket{\psi_i},
    \end{equation}
    and let $c_0$ and $c_1$ be amplitudes such that
    \begin{equation*}
        U \ket0 = c_0 \ket0 + c_1 \ket1.
    \end{equation*}

    Then we derive
    \begin{equation*}
        \infer[\trule N]{
            [\alloc q, \ket\psi]_\Gamma \xrightarrow1 \ket0_q \otimes \ket\psi,
        }{}
    \end{equation*}
    \begin{equation*}
        \infer[\trule U]{
            [\unitary U q, \ket0_q \otimes \ket\psi]_{q, \Gamma} \xrightarrow1 U_q \ket0_q \otimes \ket\psi,
        }{}
    \end{equation*}
    \begin{equation*}
        \infer[\trule Q]{
            \begin{gathered}\relax
                [\qif q S S, U_q \ket0_q \otimes \ket\psi]_{q, \Gamma} \xrightarrow{\nu_i \nu_j} \\
                \nu_j \ket0_q \otimes c_0 \ket{\psi_i} + \nu_i \ket1_q \otimes c_1 \ket{\psi_j},
            \end{gathered}
        }{
            \begin{gathered}\relax
                [S, c_0 \ket\psi]_\Gamma \xrightarrow{\nu_i} c_0 \ket{\psi_i} \\
                [S, c_1 \ket\psi]_\Gamma \xrightarrow{\nu_j} c_1 \ket{\psi_j}
            \end{gathered}
        }
    \end{equation*}
    and
    \begin{equation*}
        \infer{
            [\discard q, \nu_j \ket0_q c_0 \ket{\psi_i} + \nu_i \ket1_q c_1 \ket{\psi_j}]_{q, \Gamma} \xrightarrow\alpha \nu_j c_0 \ket{\psi_i},
        }{}
    \end{equation*}
    \begin{equation*}
        \infer{
            [\discard q, \nu_j \ket0_q c_0 \ket{\psi_i} + \nu_i \ket1_q c_1 \ket{\psi_j}]_{q, \Gamma} \xrightarrow\beta \nu_i c_1 \ket{\psi_j},
        }{}
    \end{equation*}
    so that $D$ has transitions
    \begin{equation*}
        [D, \ket\psi]_\Gamma \xrightarrow{\nu_i \nu_j \alpha} \nu_j c_0 \ket{\psi_i}, \qquad
        [D, \ket\psi]_\Gamma \xrightarrow{\nu_i \nu_j \beta} \nu_i c_1 \ket{\psi_j}.
    \end{equation*}

    This describes the superoperator
    \begin{align*}
        \ket\psi \bra\psi & \mapsto \sum_{i,j} \nu_j c_0 \ket{\psi_i} \bra{\psi_i} c_0^* \nu_j^* + \nu_i c_1 \ket{\psi_j} \bra{\psi_j} c_1^* \nu_i^* \\
        & = \sum_{i,j} |\nu_j|^2 |c_0|^2 \ket{\psi_i} \bra{\psi_i} + |\nu_i|^2 |c_1|^2 \ket{\psi_j} \bra{\psi_j} \\
        & = \sum_i |c_0|^2 \ket{\psi_i} \bra{\psi_i} + \sum_j |c_1|^2 \ket{\psi_j} \bra{\psi_j} \\
        & = \sum_i \ket{\psi_i} \bra{\psi_i}.
    \end{align*}
    where the penultimate equality follows from Eq.~\eqref{eq:normalized-nu}.
    This is the same superoperator described by Eq.~\eqref{eq:s-transitions}.
\end{proof}

In addition to this case, there are other instances where the idempotent law is known to hold.
Specifically, the law holds when all branches $S$ of the \kw{if} statement are unitary, or more generally \emph{pure}---that is, do not contain \kw{discard} or \kw{measure} statements.

\begin{theorem}
    For any pure statement $S$, the programs $(q, \Gamma; S)$ and $(q, \Gamma; \qif q S S)$ are equivalent under the operational semantics.
\end{theorem}

\begin{proof}
    We can show by structural induction that a pure statement $S$ always has a single transition
    \begin{equation*}
        [S, \ket\psi]_\Gamma \xrightarrow1 E \ket\psi.
    \end{equation*}

    The first program has transition
    \begin{equation*}
        [S, \ket\psi]_{q, \Gamma} \xrightarrow1 I_q \otimes E \ket\psi,
    \end{equation*}
    while the second has
    \begin{equation*}
        \infer[\trule Q]{
            \begin{gathered}\relax
                [\qif q S S, \ket\psi]_{q, \Gamma} \xrightarrow1 \\
                \ket0_q \otimes E \bra0_q \ket\psi + \ket1_q \otimes E \bra1_q \ket\psi,
            \end{gathered}
        }{
            \begin{gathered}\relax
                [S, \bra0_q \ket\psi]_\Gamma \xrightarrow1 E \bra0_q \ket\psi \\
                [S, \bra1_q \ket\psi]_\Gamma \xrightarrow1 E \bra1_q \ket\psi
            \end{gathered}
        }
    \end{equation*}
    which simplifies to the same final state.
\end{proof}

\section{Conclusion and Future Work}\label{sec:conclusion}

The interaction between quantum control and measurement is not yet well understood.
While multiple semantics have been proposed to reconcile these features, we have shown that the operational semantics of Barsse et al.~\cite{barsseQuantumControlGeneral2026} is more general, in the sense that its parameters can be varied to achieve a family of semantics, including the Kraus decomposition and coherent quantum operation semantics.
Further investigation is needed to determine whether there are any interesting semantics in the family aside from these two, and whether there are any semantics outside the family which successfully reconcile these language features.
There is also the question of finding a corresponding family of denotational semantics which is similarly parameterized, and giving stronger versions of our theorems based on a formal definition of observational equivalence.

Furthermore, we have corrected a misconception about what program transformations are valid in the presence of quantum controlled measurement.
Namely, while the idempotent law holds in some specific instances---when the branches are unitary or the control qubit is discarded---it does not hold in full generality for either of the denotational semantics discussed here.
While this shows an example of the difficulty in reasoning about quantum programs, it raises the question of how we should reason about them instead.
Ying's algebraic laws seem like a useful foundation, but we need to replace the idempotent law with a corrected version, investigate whether any of the other laws are violated by the more general semantics, and attempt to discover new laws that hold across the family of semantics.

Finally, there will be further difficulty integrating all three of quantum control, measurement, and recursion.
Ref.~\cite{badescuQuantumAlternationProspects2015} argues that this combination is incompatible with the semantics for recursion from QPL~\cite{selingerQuantumProgrammingLanguage2004}.
Ref.~\cite{barsseQuantumControlGeneral2026} avoids this issue by only allowing classically-controlled iteration, while other works avoid measurement instead~\cite{sabrySymmetricPatternmatchingQuantum2018,yuanTowerDataStructures2022}, but to our knowledge nobody has fully reconciled all three language features.

\section*{Acknowledgment}
\addcontentsline{toc}{section}{Acknowledgment}

The authors thank Sanad Kadu for identifying a mistake in an earlier version of the paper.
U.d.M.\ acknowledges financial support from the Arthur J.\ Schmitt Foundation.

\bibliographystyle{IEEEtranId}
\bibliography{refs.bib}

@article{araujoComputationalAdvantageQuantumcontrolled2014,
  title = {Computational Advantage from Quantum-Controlled Ordering of Gates},
  author = {Ara{\'u}jo, Mateus and Costa, Fabio and Brukner, {\v C}aslav},
  year = {2014},
  month = dec,
  journal = {Physical Review Letters},
  volume = {113},
  number = {25},
  pages = {250402},
  issn = {0031-9007, 1079-7114},
  doi = {10.1103/PhysRevLett.113.250402},
  copyright = {http://link.aps.org/licenses/aps-default-license},
  langid = {english}
}

@article{badescuQuantumAlternationProspects2015,
  title = {Quantum Alternation: Prospects and Problems},
  shorttitle = {Quantum Alternation},
  author = {B{\u a}descu, Costin and Panangaden, Prakash},
  year = {2015},
  month = nov,
  journal = {Electronic Proceedings in Theoretical Computer Science},
  volume = {195},
  pages = {33--42},
  issn = {2075-2180},
  doi = {10.4204/EPTCS.195.3}
}

@misc{barsseQuantumControlGeneral2026,
  title = {Quantum Control and General Recursion beyond the Unitary Case},
  author = {Barsse, Kathleen and P{\'e}choux, Romain and Perdrix, Simon},
  year = {2026},
  month = feb,
  number = {arXiv:2507.10466},
  eprint = {2507.10466},
  primaryclass = {cs},
  publisher = {arXiv},
  archiveprefix = {arXiv}
}

@article{colnaghiQuantumComputationProgrammable2012,
  title = {Quantum Computation with Programmable Connections between Gates},
  author = {Colnaghi, Timoteo and D'Ariano, Giacomo Mauro and Facchini, Stefano and Perinotti, Paolo},
  year = {2012},
  month = oct,
  journal = {Physics Letters A},
  volume = {376},
  number = {45},
  pages = {2940--2943},
  issn = {03759601},
  doi = {10.1016/j.physleta.2012.08.028},
  langid = {english}
}

@incollection{daveCombiningQuantumClassical2025,
  title = {Combining Quantum and Classical Control: Syntax, Semantics and Adequacy},
  shorttitle = {Combining Quantum and Classical Control},
  booktitle = {Foundations of {{Software Science}} and {{Computation Structures}}},
  author = {Dave, Kinnari and Lemonnier, Louis and P{\'e}choux, Romain and Zamdzhiev, Vladimir},
  editor = {Abdulla, Parosh Aziz and Kesner, Delia},
  year = {2025},
  volume = {15691},
  pages = {155--175},
  publisher = {Springer Nature Switzerland},
  address = {Cham},
  doi = {10.1007/978-3-031-90897-2_8},
  isbn = {978-3-031-90896-5 978-3-031-90897-2},
  langid = {english}
}

@article{goswamiExperimentsQuantumCausality2020,
  title = {Experiments on Quantum Causality},
  author = {Goswami, K. and Romero, J.},
  year = {2020},
  month = oct,
  journal = {AVS Quantum Science},
  volume = {2},
  number = {3},
  pages = {037101},
  issn = {2639-0213},
  doi = {10.1116/5.0010747},
  langid = {english}
}

@article{hirataCausalityPureQuantum2026,
  title = {Causality in Pure Quantum Computation with Quantum Control},
  author = {Hirata, Kengo and Tsukada, Takeshi},
  editor = {Faggian, Claudia and Katoen, Joost-Pieter},
  year = {2026},
  journal = {LIPIcs, Volume 380, LICS 2026},
  volume = {380},
  pages = {57:1--57:28},
  publisher = {Schloss Dagstuhl -- Leibniz-Zentrum f\"ur Informatik},
  issn = {1868-8969},
  doi = {10.4230/LIPICS.LICS.2026.57},
  copyright = {Creative Commons Attribution 4.0 International license, info:eu-repo/semantics/openAccess},
  isbn = {9783959774345},
  langid = {english}
}

@misc{hirataQuantumControlledMeasurements2024,
  title = {Quantum Controlled Measurements via Program Transformation},
  author = {Hirata, Kengo and Tsukada, Takeshi},
  year = {2024},
  month = jan,
  howpublished = {Presented at the 4th International Workshop on Programming Languages for Quantum Computing (PLanQC 2024), London, UK}
}

@incollection{sabrySymmetricPatternmatchingQuantum2018,
  title = {From Symmetric Pattern-Matching to Quantum Control},
  booktitle = {Foundations of {{Software Science}} and {{Computation Structures}}},
  author = {Sabry, Amr and Valiron, Beno{\^i}t and Vizzotto, Juliana Kaizer},
  editor = {Baier, Christel and Dal Lago, Ugo},
  year = {2018},
  volume = {10803},
  pages = {348--364},
  publisher = {Springer International Publishing},
  address = {Cham},
  doi = {10.1007/978-3-319-89366-2_19},
  isbn = {978-3-319-89365-5 978-3-319-89366-2}
}

@article{selingerQuantumProgrammingLanguage2004,
  title = {Towards a Quantum Programming Language},
  author = {Selinger, Peter},
  year = {2004},
  month = aug,
  journal = {Mathematical Structures in Computer Science},
  volume = {14},
  number = {4},
  pages = {527--586},
  issn = {0960-1295, 1469-8072},
  doi = {10.1017/S0960129504004256},
  langid = {english}
}

@article{valironSemanticsQuantumProgramming2022,
  title = {Semantics of Quantum Programming Languages: Classical Control, Quantum Control},
  shorttitle = {Semantics of Quantum Programming Languages},
  author = {Valiron, Beno{\^i}t},
  year = {2022},
  month = aug,
  journal = {Journal of Logical and Algebraic Methods in Programming},
  volume = {128},
  pages = {100790},
  issn = {23522208},
  doi = {10.1016/j.jlamp.2022.100790},
  langid = {english}
}

@misc{yingAlternationQuantumProgramming2014,
  title = {Alternation in Quantum Programming: From Superposition of Data to Superposition of Programs},
  shorttitle = {Alternation in Quantum Programming},
  author = {Ying, Mingsheng and Yu, Nengkun and Feng, Yuan},
  year = {2014},
  month = feb,
  number = {arXiv:1402.5172},
  eprint = {1402.5172},
  primaryclass = {quant-ph},
  publisher = {arXiv},
  archiveprefix = {arXiv}
}

@book{yingFoundationsQuantumProgramming2024,
  title = {Foundations of Quantum Programming},
  author = {Ying, Mingsheng},
  year = {2024},
  edition = {Second},
  publisher = {Morgan Kaufmann},
  address = {Cambridge, MA},
  isbn = {978-0-443-15942-8 978-0-443-15943-5},
  langid = {english}
}

@article{yuanTowerDataStructures2022,
  title = {Tower: Data Structures in Quantum Superposition},
  shorttitle = {Tower},
  author = {Yuan, Charles and Carbin, Michael},
  year = {2022},
  month = oct,
  journal = {Proceedings of the ACM on Programming Languages},
  volume = {6},
  number = {OOPSLA2},
  pages = {259--288},
  issn = {2475-1421},
  doi = {10.1145/3563297},
  langid = {english}
}

\end{document}